\documentclass[conference]{IEEEtran}
\IEEEoverridecommandlockouts
\usepackage{amsmath,amssymb,amsthm}
\usepackage{bm}
\usepackage{graphicx}
\usepackage{tikz}
\usetikzlibrary{arrows.meta,positioning,shapes.geometric,shapes.symbols,shapes.misc,fit,calc,decorations.pathmorphing,backgrounds}
\usepackage{cite}
\usepackage{pgfplots}
\pgfplotsset{compat=1.18}
\usepgfplotslibrary{groupplots}

\usepackage[capitalize,noabbrev]{cleveref}
\usepackage[ruled,vlined,linesnumbered]{algorithm2e}

\usepackage{booktabs}
\usepackage{siunitx}

\newtheorem{theorem}{Theorem}
\newtheorem{proposition}[theorem]{Proposition}

\DeclareMathOperator*{\expc}{\mathbb{E}}
\newcommand{\expec}[1]{\expc\left[#1\right]}

\DeclareMathOperator*{\trace}{tr}
\newcommand{\tr}[1]{\trace\left(#1\right)}

\newcommand{\norm}[1]{\left\lVert#1\right\Vert_{2}}
\newcommand{\normsq}[1]{\left\lVert#1\right\Vert_{2}^{2}}

\newcommand{\gauss}[1]{\mathcal{N}\left(\bm{0}, #1\right)}

\newcommand{\eye}{\bm{\mathrm{I}}}

\newcommand{\re}[1]{\text{Re}\left[ #1 \right]}

\newcommand{\herm}{^{\mathsf{H}}}
\newcommand{\tran}{^{\mathsf{T}}}

\newcommand{\C}{\mathbb{C}}
\newcommand{\R}{\mathbb{R}}
\newcommand{\ex}{\mathrm{e}}
\newcommand{\jma}{\mathrm{j}}

\newcommand{\xhat}{\widehat{\bm{x}}}
\newcommand{\xbar}{\overline{\bm{x}}}
\newcommand{\ybar}{\overline{\bm{y}}}
\newcommand{\ubar}{\overline{\bm{u}}}
\newcommand{\xdel}{\delta\bm{x}}
\newcommand{\xhdel}{\delta\widehat{\bm{x}}}
\newcommand{\ydel}{\delta\bm{y}}
\newcommand{\udel}{\delta\bm{u}}
\newcommand{\fx}{\bm{F}_{\x_n}}
\newcommand{\fu}{\bm{F}_{\bu_n}}
\newcommand{\gx}{\bm{G}_{\x_n}}
\newcommand{\gu}{\bm{G}_{\bu_n}}
\newcommand{\cx}{\bm{c}_{\x_n}}
\newcommand{\cu}{\bm{c}_{\bu_n}}
\newcommand{\cxx}{\bm{C}_{\x\x_{n}}}
\newcommand{\cuu}{\bm{C}_{\bu\bu_{n}}}
\newcommand{\cxu}{\bm{C}_{\x\bu_{n}}}
\newcommand{\cux}{\bm{C}_{\bu\x_{n}}}

\newcommand{\lff}{\bm{l}_n}
\newcommand{\lfb}{\bm{L}_n}
\newcommand{\kn}{\bm{K}_n}
\newcommand{\sige}{\bm{\Sigma}^{\bm{e}}}
\newcommand{\sigv}{\bm{\Sigma}_{\bm{v}_n}}
\newcommand{\sigw}{\bm{\Sigma}_{\bm{w}_n}}

\newcommand{\s}{\bm{s}}
\newcommand{\x}{\bm{x}}
\newcommand{\y}{\bm{y}}
\newcommand{\ch}{\bm{H}}

\newcommand{\bw}{\bm{w}}

\newcommand{\bv}{\bm{v}}

\newcommand{\bxi}{\bm{\xi}}

\newcommand{\bu}{\bm{u}}

\newcommand{\nt}{N_{T}}

\newcommand{\nr}{N_{R}}

\newcommand{\precc}{\bm{f}_{c, n}}
\newcommand{\precn}{\bm{f}_{n}}
\newcommand{\precs}{\bm{f}_{s, n}}

\newcommand{\ar}{\bm{a}_{R}}
\newcommand{\at}{\bm{a}_{T}}

\newcommand{\br}[1]{\left( #1 \right)}

\newcommand{\brcur}[1]{\left\{ #1 \right\}}

\newcommand{\vup}{\mathrm{v}}                    %
\newcommand{\bvup}{\mathbf{v}}                   %
\renewcommand{\bw}{\mathbf{w}}                   %
\renewcommand{\sigv}{\bm{\Sigma}_{\mathbf{v}_n}} %
\renewcommand{\sigw}{\bm{\Sigma}_{\mathbf{w}_n}} %

\crefname{algocf}{Algorithm}{Algorithms}
\Crefname{algocf}{Algorithm}{Algorithms}

\numberwithin{equation}{section}

\renewcommand{\textcolor}[2]{}

\begin{document}

\bstctlcite{bstctl:conf}

\title{Navigate, Communicate, Sense: Motion Control and Physical Layer Design for Bistatic Robotic ISAC
\thanks{
This work was supported by the German Federal Ministry of Research, Technology
and Space (BMFTR) under Grants 16KISS013 (CommUnity), 16KIS2414 (6G-life,
``Souver{\"a}n. Digital. Vernetzt.'') and 16KIS2462 (AISAC), and by the German
Research Foundation (DFG) under Project ID 565653523 (Priority Programme
SPP~2378 ``Resilient Worlds'') and Project ID 390696704 (Germany's Excellence
Strategy, EXC~2050/2, Cluster of Excellence ``Centre for Tactile Internet with
Human-in-the-Loop'' (CeTI), TUD Dresden University of Technology).
}}

\author{
\IEEEauthorblockN{
Vlad~C.~Andrei\IEEEauthorrefmark{1},
Xinyang Li\IEEEauthorrefmark{1},
Aladin~Djuhera\IEEEauthorrefmark{1},
Amin~Seffo\IEEEauthorrefmark{1},
Ullrich~J.~M\"onich\IEEEauthorrefmark{1},
Holger~Boche\IEEEauthorrefmark{1}}
\IEEEauthorblockA{\IEEEauthorrefmark{1}Technical University of Munich, Munich, Germany\\
}
}

\maketitle

\begin{abstract}
In future 6G networks with native integrated sensing and communication
(ISAC), an autonomous agent must navigate, communicate, and sense from a
single waveform a base station (BS) sends,
as well as act on an estimate that this very waveform has to
produce. Every joule steered toward sensing degrades the data link, and
every trajectory deviation improves one channel while worsening another.
Resolving this three-way conflict is essential.
We formalize this as the joint design of wireless resource
allocation, beamforming, state estimation, and motion control and solve
it by casting it as a finite-horizon partially observable
stochastic optimal control problem over a state-dependent MIMO-OFDM
channel in bistatic ISAC mode.

We propose an efficient and provably locally convergent algorithm that
alternates between a wireless subproblem and a control and estimation
subproblem.
The first is solved via an iterative per-slot maximization
over powers and beamformers, which reaches a coordinatewise optimum in few iterations.
The second is solved by an estimation-aware iterative
linear-quadratic Gaussian (iLQG) recursion, which optimizes the
trajectory and estimates the state with the sensing signal as its
measurement model.
Numerical results validate the theory and expose a three-way trade-off
governed by the allocated resources and by the geometry, giving new
insights into wireless-control-estimation co-design.
\end{abstract}


\section{Introduction}
\label{sec:intro}

6G will integrate sensing natively into the communication waveform,
driving applications across vehicle-to-everything, the Internet of
Things, and autonomous robotics~\cite{wei-qu-wang-2023-iot-isac-survey}.
Unlocking it requires agents that co-optimize their wireless strategy
and their control policy. For such an agent the MIMO-OFDM channel is not
an external disturbance but a \emph{state-dependent measurement}, its
parameters smooth and known functions of the robot pose. The coupling
creates a three-way conflict, since the power and beamforming split
between communication and sensing sets both the data rate and the
quality of the estimate the controller relies on.

Existing ISAC optimizers address the rate--CRB
trade-off~\cite{xiong-etal-2023-tit-isac-tradeoff,liu-liu-li-masouros-eldar-2022-tsp-crb-beam}%
under \emph{fixed} geometry, with no estimator in the loop and no
controller adapting the pose. UAV-trajectory ISAC
work~\cite{deng-fang-wang-2023-twc-uav-isac,xu-li-andrei-2025-uav-isac} 
pairs trajectory design with waveform optimization, but assumes
point-mass kinematics, unbounded inputs, and channel-level CRB, with no
state estimation. On the control side,
iLQG~\cite{li-todorov-2007-iLQG} 
and belief-space
planning~\cite{roulet-srinivasa-drusvyatskiy-harchaoui-2019-icml} are
estimation-aware, yet their measurement model is a camera or LIDAR,
never the wireless channel. To the best of our knowledge, no prior work
closes the loop between ISAC resource allocation and stochastic motion
planning. Our prior work~\cite{andrei2025joint} established
estimation-aware control over
point-to-point MIMO-OFDM channels. We extend it to bistatic ISAC and,
for the first time, bring power allocation and beamforming into the
joint optimization. Our contributions are as follows:

    \textit{(i)} We formulate the joint ISAC resource allocation, estimation,
    and control problem as a finite-horizon stochastic optimal control
    problem that captures the tracking--rate--sensing trade-off under a
    shared per-slot power budget.

    \textit{(ii)} We propose a scalable solution by decomposing the problem into
    a wireless and a control/estimation subproblem, solved in
    alternation.

    \textit{(iii)} For the wireless subproblem, we develop a fast, per-slot
    solver based on three-block alternating maximization that
    converges to a coordinatewise optimum.

    \textit{(iv)} For control and estimation, we employ iLQG 
    \cite{andrei2025joint,li-todorov-2007-iLQG} with the wireless
    sensing signal as measurement model to obtain a locally optimal
    trajectory and state estimate.

    \textit{(iv)} We prove monotone convergence to a block-stationary point
    and validate all findings numerically.

\section{System Model and Problem Formulation}
\label{sec:system-model}

\subsection{System and Channel Model}
\label{sec:sys:scenario}

We consider the bistatic ISAC configuration of \cref{fig:scenarios}. A
static base station (BS) transmits a dual-functional MIMO-OFDM
waveform, and a mobile robotic UE receives a direct BS-to-UE path
(data) superimposed on a BS-to-target-to-UE reflection (sensing). The
UE must at once (i)~reach a terminal pose under bounded actuation,
(ii)~sustain a high-rate downlink, and (iii)~localize a static point
target from that waveform alone.

\definecolor{c@bs}{RGB}{45,85,160}      %
\definecolor{c@rob}{RGB}{104,152,104}   %
\definecolor{c@tgt}{RGB}{158,106,196}   %
\definecolor{c@sens}{RGB}{198,58,48}    %
\definecolor{c@vel}{RGB}{224,132,32}    %

\begin{figure}[t]
\centering
\begin{tikzpicture}[
    >={Latex[length=1.5mm]},
    font=\scriptsize,
    scale=0.98,
    comms/.style={->,c@bs,line width=0.9pt},
    sens/.style={->,c@sens,line width=0.9pt,dash pattern=on 2.2pt off 1.6pt},
    axis/.style={->,gray!75!black,thin,dash pattern=on 1.6pt off 1.2pt},
    ang/.style={gray!45!black,line width=0.5pt},
    lbl/.style={fill=white,inner sep=0.6pt},
    ula/.pic={
      \draw[line width=1.0pt] (-0.46,0) -- (0.46,0);
      \foreach \k in {-0.38,-0.23,-0.08,0.08,0.23,0.38}{
        \draw[line width=0.6pt] (\k,0) -- (\k,0.14);
        \fill (\k,0.14) circle (0.026);
      }
    },
    robot/.pic={
      \fill[black!55,rounded corners=0.4pt] (-0.19,0.16) rectangle (0.06,0.27);
      \fill[black!55,rounded corners=0.4pt] (-0.19,-0.27) rectangle (0.06,-0.16);
      \draw[fill=c@rob,rounded corners=1.2pt,line width=0.5pt]
            (-0.30,-0.19) rectangle (0.30,0.19);
    },
]
  \coordinate (AU) at (6.55,3.40);   %
  \coordinate (BS) at (5.05,0.85);   %
  \coordinate (OB) at (0.45,2.45);   %
  \coordinate (CU) at ($(AU)+(34:0.40)$);   %

  \begin{scope}[on background layer]
    \fill[c@bs,opacity=0.10]
      (BS) -- ++(49.5:2.1) arc[start angle=49.5,end angle=69.5,radius=2.1] -- cycle;
    \fill[c@sens,opacity=0.10]
      (BS) -- ++(150.8:2.1) arc[start angle=150.8,end angle=170.8,radius=2.1] -- cycle;
  \end{scope}
  \node[c@bs,anchor=west,inner sep=1pt]  at ($(BS)+(52:2.10)$)  {$\precc$};
  \node[c@sens,anchor=east,inner sep=1pt] at ($(BS)+(170:1.88)$) {$\precs$};

  \draw[comms,shorten <=0.26cm,shorten >=0.32cm] (BS) -- (AU);
  \draw[sens,shorten <=0.26cm,shorten >=0.20cm]  (BS) -- (OB);
  \draw[sens,shorten <=0.20cm,shorten >=0.32cm]  (OB) -- (AU);

  \draw[fill=c@tgt,line width=0.5pt] (OB) circle (0.16);
  \node[align=center,anchor=south] at ($(OB)+(0,0.26)$)
       {Object\\[-1.5pt] $\x_n^{\mathrm{O}}$};

  \draw[line width=0.5pt] (BS) -- ($(BS)+(300:0.46)$);
  \draw[fill=c@bs,rounded corners=1.2pt,line width=0.5pt]
        ($(BS)+(300:0.68)+(30:-0.36)+(120:-0.17)$) rectangle
        ($(BS)+(300:0.68)+(30:0.36)+(120:0.17)$);
  \pic[rotate=30] at (BS) {ula};
  \fill (BS) circle (0.032);
  \draw[axis] (BS) -- ++(30:0.88);
  \node[lbl,anchor=west] at ($(BS)+(30:1.00)$) {$x'$};
  \draw[axis] (BS) -- ++(120:1.10);
  \node[lbl,anchor=south] at ($(BS)+(120:1.22)$) {$y'$};
  \draw[gray!60,thin,dash pattern=on 1.2pt off 1.2pt] (BS) -- ++(0:1.30);
  \draw[ang,->] ($(BS)+(0:0.60)$) arc[start angle=0,end angle=30,radius=0.60];
  \node[lbl] at ($(BS)+(6:1.20)$) {$\varphi_B$};
  \draw[ang,->] ($(BS)+(120:0.62)$) arc[start angle=120,end angle=59.5,radius=0.62];
  \node[lbl] at ($(BS)+(86:0.88)$) {$\psi_1$};
  \draw[ang,->] ($(BS)+(120:0.84)$) arc[start angle=120,end angle=160.8,radius=0.84];
  \node[lbl] at ($(BS)+(141:1.10)$) {$\psi_2$};
  \node[anchor=west,align=left] at ($(BS)+(300:0.68)+(0.62,0)$)
       {ISAC BS\\[-1.5pt] $\x_p^{\mathrm{B}}$};

  \draw[line width=0.5pt] (AU) -- (CU);
  \pic[rotate=124] at (CU) {robot};
  \pic[rotate=124] at (AU) {ula};
  \fill (AU) circle (0.032);
  \draw[axis] (AU) -- ++(214:1.45) node[anchor=north,fill=white,inner sep=1pt] {$y'$};
  \draw[axis] (AU) -- ++(124:0.75) node[anchor=east,fill=white,inner sep=1pt] {$x'$};
  \draw[gray!60,thin,dash pattern=on 1.2pt off 1.2pt] (CU) -- ++(0:0.60);
  \draw[->,c@vel,line width=1.0pt] (CU) -- ++(124:0.70);
  \node[c@vel,anchor=south east,inner sep=1pt] at ($(CU)+(124:0.72)$) {$\bv_{U,n}$};
  \draw[ang,->] ($(CU)+(0:0.52)$) arc[start angle=0,end angle=124,radius=0.52];
  \node[lbl] at ($(CU)+(62:0.74)$) {$\varphi_{U,n}$};
  \draw[ang,->] ($(AU)+(214:0.82)$) arc[start angle=214,end angle=239.5,radius=0.82];
  \node[lbl] at ($(AU)+(229:1.15)$) {$\theta_1$};
  \draw[ang,->] ($(AU)+(214:1.02)$) arc[start angle=214,end angle=188.9,radius=1.02];
  \node[lbl] at ($(AU)+(200:1.30)$) {$\theta_2$};
  \node[anchor=west,align=left] at ($(CU)+(0.07,-0.72)$)
       {ISAC Robot\\[-1.5pt] $\x_{p,n}^{\mathrm{U}}$};

  \path (BS) -- (AU)
        node[lbl,sloped,below,pos=0.45,inner sep=1.5pt] {$\beta_1,\tau_1$};
  \path (OB) -- (AU)
        node[lbl,sloped,above,pos=0.40,inner sep=1.5pt] {$\beta_2,\tau_2$};

  \begin{scope}[shift={(0.10,0.15)}]
    \draw[->,line width=0.6pt] (0,0) -- (0.46,0) node[anchor=west,inner sep=1.5pt] {$x$};
    \draw[->,line width=0.6pt] (0,0) -- (0,0.46) node[anchor=south,inner sep=1.5pt] {$y$};
  \end{scope}
\end{tikzpicture}
\caption{Bistatic ISAC scenario. The BS steers a dual-functional MIMO-OFDM
waveform toward the robotic UE along the direct path $\bxi_1(\x_n)$, which
carries the data, and toward the object along the reflected path
$\bxi_2(\x_n)$, which carries the sensing information. 
}
\label{fig:scenarios}
\end{figure}
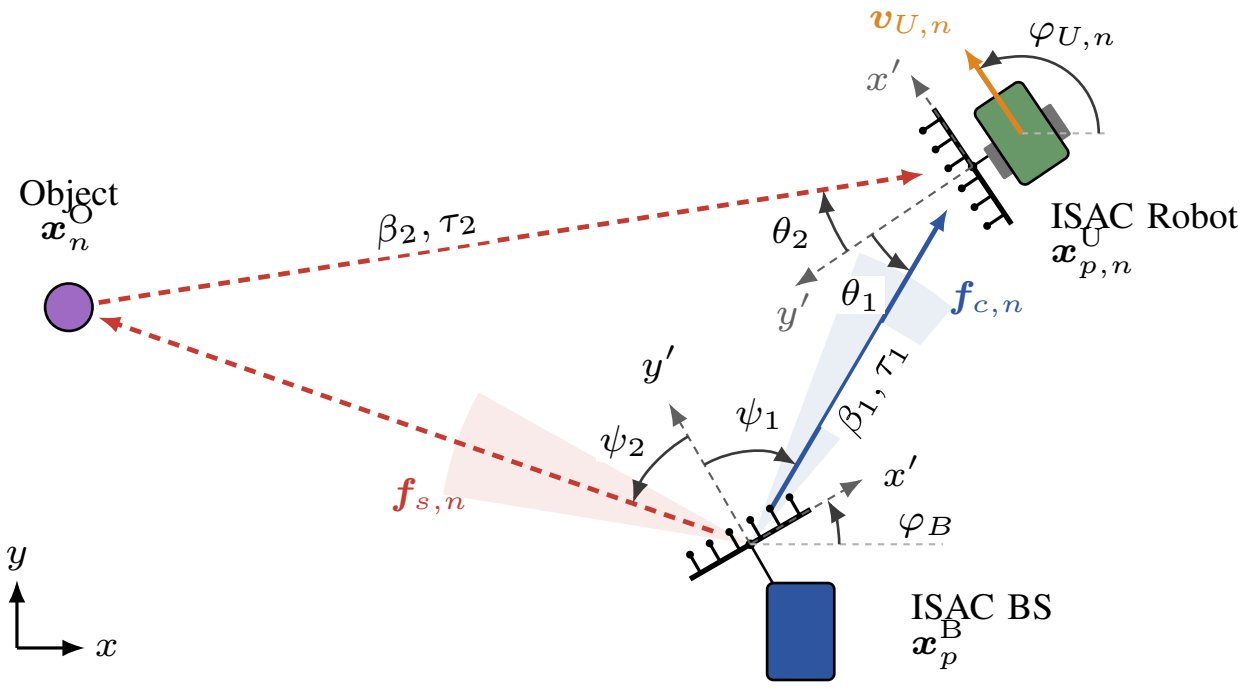

The UE evolves according to a 4-D unicycle model with state vector
$\x_n^{\mathrm{U}} = [x_{U,n},\, y_{U,n},\, v_{U,n},\,
\varphi_{U,n}]\tran$ collecting planar position, forward speed, and
heading, and control input $\bu_n = [a_n,\, \omega_n]\tran \in \R^{N_u}$ consisting
of the linear acceleration and angular velocity, subject to box
constraints
$a_n \in [a_{\min}, a_{\max}]$,
$\omega_n \in [\omega_{\min}, \omega_{\max}]$. The slot-rate
Euler--Maruyama discretization at step size $\Delta T$ reads
\begin{equation}
  \label{eq:ue-discrete}
  \begin{aligned}
    x_{U,n+1}        &= x_{U,n} + v_{U,n}\,\Delta T \cos\varphi_{U,n} + \vup_{x,n}, \\
    y_{U,n+1}        &= y_{U,n} + v_{U,n}\,\Delta T \sin\varphi_{U,n} + \vup_{y,n}, \\
    v_{U,n+1}        &= v_{U,n} + a_n\,\Delta T + \vup_{v,n}, \\
    \varphi_{U,n+1}  &= \varphi_{U,n} + \omega_n\,\Delta T + \vup_{\varphi,n},
  \end{aligned}
\end{equation}
driven by the zero-mean Gaussian process noise
\begin{equation}
  \label{eq:ue-noise}
  \begin{aligned}
    \bvup_n^{\mathrm{U}} &\triangleq [\vup_{x,n},\, \vup_{y,n},\,
      \vup_{v,n},\, \vup_{\varphi,n}]\tran \\
    &\sim \gauss{\Delta T\,\mathrm{diag}(\sigma_x^2,
      \sigma_y^2, \sigma_v^2, \sigma_\varphi^2)}.
  \end{aligned}
\end{equation}
The BS pose $\x_n^{\mathrm{B}} = [x_B, y_B, \varphi_B]\tran$ and the
target position $\x_n^{\mathrm{O}} = [x_O, y_O]\tran$ are static up to a
small random walk of variances $\sigma_B^2$ and $\sigma_O^2$. Stacking
the three entities into the $N_x = 9$ dimensional joint state
$\x_n = [(\x_n^{\mathrm{U}})\tran,\, (\x_n^{\mathrm{B}})\tran,\,
(\x_n^{\mathrm{O}})\tran]\tran$, with position sub-vectors
$\x_{p,n}^{\mathrm{U}} = [x_{U,n}, y_{U,n}]\tran$ and
$\x_{p}^{\mathrm{B}} = [x_B, y_B]\tran$, gives the compact dynamics
\begin{equation}
  \label{eq:dyn-compact}
  \x_{n+1} = \bm{f}(\x_n, \bu_n) + \bvup_n,
  \qquad
  \bvup_n \sim \gauss{\sigv},
\end{equation}
with $\sigv \succ \bm{0}$ block-diagonal in the per-entity covariances.

The UE sees both paths of \cref{fig:scenarios} superimposed, so the
channel on resource element~$m$ is
\begin{equation}
  \label{eq:channel-composite}
  \ch_{m,n}(\x_n) = \ch_{m,n}^{(1)}(\x_n) + \ch_{m,n}^{(2)}(\x_n),
\end{equation}
which serves communication and sensing at once. Each path is rank one,
\begin{equation}
  \label{eq:channel-path}
  \ch_{m,n}^{(\ell)}(\x_n)
  = \beta_\ell\,\ar(\theta_\ell)\at\herm(\psi_\ell)\,
  \ex^{-\jma 2\pi(\tau_\ell\,c_m\,\Delta f
  - f_{D,\ell}\,k_m\,T_s)},
\end{equation}
with $\at(\cdot) \in \C^{\nt}$, $\ar(\cdot) \in \C^{\nr}$ the
half-wavelength ULA steering vectors, $(c_m, k_m)$ the subcarrier and
symbol of element~$m$, $\Delta f$ the subcarrier spacing, and $T_s$ the
symbol duration. Path~$\ell$ is fixed by five parameters,
\begin{equation}\label{eq:xi-state}
  \bxi_\ell(\x_n) \triangleq
  [\beta_\ell,\, \tau_\ell,\, f_{D,\ell},\,
  \theta_\ell,\, \psi_\ell]\tran(\x_n) \in \R^5,
\end{equation}
namely gain, delay, Doppler, AoA, and AoD, so the entire state
dependence enters through this one vector. It follows from the
inter-entity distances and the UE velocity,
\begin{equation}\label{eq:geometry}
  \begin{alignedat}{2}
    d_{\mathrm{BU},n} &\triangleq \norm{\x_{p}^{\mathrm{B}} - \x_{p,n}^{\mathrm{U}}}, &\;\;
    d_{\mathrm{OU},n} &\triangleq \norm{\x_n^{\mathrm{O}} - \x_{p,n}^{\mathrm{U}}}, \\
    d_{\mathrm{BO}}   &\triangleq \norm{\x_{p}^{\mathrm{B}} - \x_n^{\mathrm{O}}}, &\;\;
    \bv_{U,n}         &\triangleq v_{U,n}[\cos\varphi_{U,n}, \sin\varphi_{U,n}]\tran,
  \end{alignedat}
\end{equation}
with wavelength $\lambda \triangleq c/f_c$. For the direct path
($\ell = 1$, Friis) and the bistatic reflection ($\ell = 2$,
bistatic-radar equation),
\begin{equation}\label{eq:path-params-bi}
  \begin{aligned}
    \beta_1 &= \tfrac{\lambda}{4\pi d_{\mathrm{BU},n}}, &
    \tau_1  &= \tfrac{d_{\mathrm{BU},n}}{c}, \\
    \beta_2 &= \tfrac{\lambda\sqrt{\sigma_{\mathrm{RCS}}}}
                     {(4\pi)^{3/2}\,d_{\mathrm{BO}}\,d_{\mathrm{OU},n}}, &
    \tau_2  &= \tfrac{d_{\mathrm{BO}}+d_{\mathrm{OU},n}}{c}, \\
    f_{D,1} &= -\tfrac{\hat{\bm{r}}_{\mathrm{BU},n}\!\tran\bv_{U,n}}{\lambda}, &
    f_{D,2} &= -\tfrac{\hat{\bm{r}}_{\mathrm{OU},n}\!\tran\bv_{U,n}}{\lambda},
  \end{aligned}
\end{equation}
with $\hat{\bm{r}}_{\mathrm{BU},n}$, $\hat{\bm{r}}_{\mathrm{OU},n}$ the
unit directions toward the UE and $\sigma_{\mathrm{RCS}}$ the radar
cross section. With
$\mathrm{at2}(\bm{a}) \triangleq \mathrm{atan2}(a_2, a_1)$, the
broadside convention gives
\begin{equation}\label{eq:angles}
  \begin{aligned}
    \psi_{\ell,n} &= \tfrac{\pi}{2}
      - \mathrm{at2}(\x_{p}^{\mathrm{rx}} - \x_{p}^{\mathrm{tx}})
      - \varphi_{\mathrm{tx}}, \\
    \theta_{\ell,n} &= \tfrac{\pi}{2}
      - \mathrm{at2}(\x_{p}^{\mathrm{tx}} - \x_{p}^{\mathrm{rx}})
      - \varphi_{\mathrm{rx}},
  \end{aligned}
\end{equation}
at the path endpoints, $\mathrm{tx}$ and $\mathrm{rx}$ denoting its
transmitting and receiving entity. Every entry of $\bxi_\ell(\x_n)$ is
thus smooth and known in $\x_n$, which is what couples the wireless
problem to the trajectory optimizer.

The coupling runs both ways. Motion changes the distances and angles in
\cref{eq:path-params-bi} and with them the channel matrices, while the
estimate driving the controller depends on the power and beamforming
gain assigned to sensing. Neither side can be fixed without displacing
the other, which is the dependence broken in \cref{sec:proposed}.
This scenario is the simplest one carrying that full coupling, chosen
to expose the mechanism. The framework needs only differentiability of
the channel parameters in the state, and everything else is
interchangeable. Multi-user and multi-target settings follow by
stacking per-agent states in \cref{eq:ue-discrete}.

Three-dimensional platforms follow by exchanging the unicycle for
6-DoF dynamics and the ULAs for planar arrays.
Differentiability is not confined to closed-form geometry either. Where
blockage and NLoS propagation defeat \cref{eq:path-params-bi}, a
real-time multimodal digital
twin~\cite{andrei2024digital,andrei2025digital} tracks the scene and a
differentiable ray tracer~\cite{hoydis2024sionnart}  returns the same gradients from measured
data. With these two ingredients, any agent whose channel parameters
are differentiable in its own state is sensed, scheduled, and steered
by the machinery developed here, the substrate for agentic 6G
infrastructure.%

\subsection{Signal and Measurement Model}
\label{sec:sys:signal}

At each resource element $m = 1, \dots, M$, the BS transmits the
dual-functional signal
\begin{equation}
  \label{eq:signal-ISAC}
  \s_{m,n}
  = \sqrt{p_{c,m,n}}\,\precc\,s_{c,m,n}
  + \sqrt{p_{s,m,n}}\,\precs\,s_{s,m,n},
\end{equation}
consisting of an i.i.d.\ communication symbol
$s_{c,m,n} \sim \mathcal{CN}(0,1)$ and a deterministic unit-power
sensing probe $|s_{s,m,n}|^2 = 1$ known to the receiver, steered by
unit-norm beamformers $\precc, \precs \in \C^{\nt}$ and weighted by
non-negative per-RE powers. 
We make this choice, since this superposition 
has been shown to be optimal at high SNRs~\cite{xiong-etal-2023-tit-isac-tradeoff}
and lends itself easily to practical implementations. 
The total per-slot power is constrained by
\begin{equation}
  \label{eq:power-budget}
  \sum_{m=1}^M \big(p_{c,m,n}\,\normsq{\precc}
  + p_{s,m,n}\,\normsq{\precs}\big) \leq P.
\end{equation}
The per-slot design variables are
\begin{equation}\label{eq:wireless-vars}
  \begin{aligned}
    \bm{p}_n &\triangleq [p_{c,1,n},\, p_{s,1,n},\, \dots,\,
      p_{c,M,n},\, p_{s,M,n}]\tran \in \R_+^{2M}, \\
    \precn   &\triangleq [\precc\tran,\, \precs\tran]\tran \in \C^{2\nt}.
  \end{aligned}
\end{equation}
The UE receives $\widetilde{\y}_{m,n} = \ch_{m,n}(\x_n)\,\s_{m,n} +
\widetilde{\bw}_{m,n}$ with
$\widetilde{\bw}_{m,n} \sim \mathcal{CN}(\bm{0}, \sigma_w^2\eye_{\nr})$.
Stacking the $M$ receive vectors and splitting into real and imaginary
parts gives
\begin{equation}
  \label{eq:meas-full}
  \y_n = \bm{g}_n(\x_n, \bu_n) + \bw_n \in \R^{N_y},
\end{equation}
with $N_y = 2M\nr$ and $\bw_n \sim \gauss{\sigw}$,
$\sigw = \tfrac{\sigma_w^2}{2}\eye_{N_y}$. Because the direct path
exposes the BS-to-UE geometry, this measurement alone gives full-state
observability without auxiliary sensors.

\subsection{Metrics and Problem Formulation}
\label{sec:metrics}

Since the composite channel $\ch_{m,n}(\x_n)$ serves both
communication and sensing, the per-slot information rate and sensing SNR
are explicit functions of the state and the wireless variables:
\begin{align}\label{eq:rate}
R_n &= \sum_{m=1}^{M} \log\!\Big(1
 + \tfrac{p_{c,m,n}}{\sigma_w^2}\,
 \normsq{\ch_{m,n}\,\precc}\Big),\\
\gamma_{S,n} &=
 \tfrac{1}{\sigma_w^2}\sum_{m=1}^M
 \big( p_{c,m,n}\,\normsq{\ch_{m,n}\,\precc} \\ \nonumber
 &\qquad\qquad\quad + p_{s,m,n}\,\normsq{\ch_{m,n}\,\precs} \big).
\label{eq:gammaS-design}
\end{align}
A standard figure of merit in the ISAC
literature~\cite{wei-qu-wang-2023-iot-isac-survey}, $\gamma_S$ is also
a principled proxy for estimation quality, since at fixed geometry the
Fisher information about $\bxi_2(\x_n)$ scales linearly with it. It is
moreover linear in the powers and quadratic in the beamformers' norm,
which yields the closed-form eigenvector solution of
\cref{sec:wireless}. Thus, the per-slot stage
cost weights tracking, communication, and sensing,
\begin{equation}\label{eq:stage_cost}
    c_n(\x_n, \bu_n) = \mu_t\, c^{(tr)}_n(\x_n, \bu_n)
    + \mu_C\, c^{(c)}_n(\x_n) + \mu_S\, c^{(s)}_n(\x_n),
\end{equation}
with quadratic tracking cost $c^{(tr)}_n \triangleq
(\x_n - \x_n^{\mathrm{ref}})\tran\bm{Q}_n(\x_n - \x_n^{\mathrm{ref}})
+ \bu_n\tran\bm{R}_u\bu_n$, $\bm{Q}_n \succeq \bm{0}$,
$\bm{R}_u \succ \bm{0}$, and $c^{(c)}_n \triangleq -R_n$,
$c^{(s)}_n \triangleq -\gamma_{S,n}$. As we will see later, the weights
$(\mu_t, \mu_C, \mu_S) \geq 0$ determine the point on the
capacity--distortion--goal (CDG) region, and the terminal cost
$c_N(\x_N) = c_n(\x_N, \bm{0})$ uses $\bm{Q}_N \succ \bm{Q}_n$ to
enforce arrival.

Stacking gives $\bm{U} \triangleq [\bu_0\tran, \dots,
\bu_{N-1}\tran]\tran$ and $\bm{W} \triangleq [\bm{p}_0\tran,\, \bm{f}_0\tran,
\dots,\, \bm{p}_N\tran,\, \bm{f}_N\tran]\tran$, with per-slot feasible set
\begin{align}\label{eq:wireless_set}\tag{W}
    \mathcal{W} \triangleq \bigl\{ (\bm{p}_n, \precn) : \; &
    \bm{p}_n \geq \bm{0},\;
    \bm{1}\tran \bm{p}_n \leq P, \\ \nonumber
    &\normsq{\precc} \leq 1,\;
    \normsq{\precs} \leq 1 \bigr\}.
\end{align}
The joint design problem then reads
\begin{align}\label{eq:problem}\tag{P-1}
    \min_{\bm{U},\, \bm{W}} \;& J(\bm{U}, \bm{W}) \triangleq
    \expec{c_N(\x_N) + \sum_{k=0}^{N-1} c_k(\x_k, \bu_k)} \\ \nonumber
    \text{s.t.} \quad &\bu_n \in \mathcal{U},\;
    \bu_n = \pi(\xhat_n),\;
    (\bm{p}_n, \precn) \in \mathcal{W},\; \forall n,
\end{align}
where $\mathcal{U} = [a_{\min}, a_{\max}] \times
[\omega_{\min}, \omega_{\max}]$ and $\xhat_n$ is the estimate available
to the controller.
Problem~\eqref{eq:problem} is non-convex and tightly coupled. The
wireless variables affect the controller through the estimation quality,
since the filter gains of \cref{sec:control} depend on $\bm{g}_n$ and
hence on $\bm{p}_n$ and $\precn$, while the trajectory determines the
state-dependent channel realizations seen by the wireless optimizer. We
decouple this bidirectional dependence by alternating between a per-slot
wireless sub-solver (\cref{sec:wireless}) and an iLQG-based control and
estimation step (\cref{sec:control}), proving convergence of the
alternation in \cref{sec:proposed}.

\section{Wireless Subproblem}
\label{sec:wireless}

When the trajectory $(\overline{\bm{X}}, \overline{\bm{U}})$ is held fixed, the channel
matrices $\ch_m \triangleq \ch_{m,n}(\xbar_n)$ become known constants at each slot $n$, and
the wireless optimization separates into $N$ independent per-slot
problems that can be solved in parallel. Dropping the slot index $n$
from \cref{eq:wireless-vars},
the
per-slot subproblem reads
\begin{align}
    &\max_{(\bm{p},\, \bm{f}_c,\, \bm{f}_s)\, \in\, \mathcal{W}}\;
    \Phi(\bm{p}, \bm{f}_c, \bm{f}_s)
    \triangleq \mu_C \sum_{m=1}^{M} \log\!\br{1 + \tfrac{p_{c,m}}{\sigma_w^2}\,\normsq{\ch_{m}\,\bm{f}_c}} \nonumber \\
    &+ \tfrac{\mu_S}{\sigma_w^2} \sum_{m=1}^{M} \!\br{p_{c,m}\,\normsq{\ch_{m}\,\bm{f}_c} + p_{s,m}\,\normsq{\ch_{m}\,\bm{f}_s}}.
    \label{eq:wireless_stencil} \tag{P-W}
\end{align}
Problem~\eqref{eq:wireless_stencil} is non-convex
through the bilinear coupling of powers and beamformers,
so we propose an efficient solution by
alternating maximization over the blocks $\bm{p}$, $\bm{f}_s$, $\bm{f}_c$,
which achieves a coordinatewise optimum.

\paragraph{$\bm{p}$-Block}
For fixed beamformers the rate terms are concave in each $p_{c,m}$ and
the sensing SNR is linear in $\bm{p}$, so $\Phi$ is concave over the
polytope
$\{\bm{p} \geq \bm{0},\, \bm{1}\tran\bm{p} \leq P\}$ and admits a
globally optimal solution via e.g. bisection.

\paragraph{$\bm{f}_s$-Block}
Differentiating the Lagrangian of \eqref{eq:wireless_stencil} with respect to $\bm{f}_s^*$ and deriving the stationarity conditions
yields the standard Hermitian eigenproblem
$\bm{M}_s \bm{f}_s = \lambda_s \bm{f}_s$ with
\begin{equation}\label{eq:Qs}
  \bm{M}_s \triangleq
    \sum_{m=1}^{M} \dfrac{\mu_S p_{s,m}}{\sigma_w ^2}\, \ch_{m}\herm \ch_{m},
\end{equation}
whose globally optimal solution is the dominant eigenvector
$\bm{f}_s^\star = \bm{v}_{\max}(\bm{M}_s)$, obtained in closed form.

\paragraph{$\bm{f}_c$-Block}
Again, from the stationarity conditions of \eqref{eq:wireless_stencil} in $\bm{f}_c$,
one obtains a \emph{nonlinear} eigenproblem
$\bm{M}(\bm{f}_c)\,\bm{f}_c = \lambda_c\,\bm{f}_c$, where
\begin{align}\label{eq:Mfc}
  \bm{M}(\bm{f}_c) &\triangleq
    \mu_C \sum_{m=1}^{M}
    \frac{p_{c,m} / \sigma_w^2}
    {1 + \frac{p_{c,m}}{\sigma_w^2}\,
    \normsq{\ch_{m}\, \bm{f}_c}}\,
    \ch_{m}\herm \ch_{m} \nonumber \\
  &\quad+ \tfrac{\mu_S}{\sigma_w^2} \sum_{m=1}^{M} p_{c,m}\,
    \ch_{m}\herm \ch_{m},
\end{align}
depends on $\bm{f}_c$ itself through the rate denominators, making the
problem fundamentally different from the linear case. A natural
fixed-point strategy is to freeze $\bm{M}$ at the current iterate
$\bm{f}_c^{(k)}$ and compute the dominant eigenvector
$\widetilde{\bm{f}}_c = \bm{v}_{\max}(\bm{M}(\bm{f}_c^{(k)}))$.
Any fixed point of this map satisfies the KKT conditions, which makes
the strategy tempting, yet it is unusable on its own.

The candidate $\widetilde{\bm{f}}_c$ maximizes the Rayleigh quotient of
the frozen matrix rather than the actual objective, so the full step
from $\bm{f}_c^{(k)}$ to $\widetilde{\bm{f}}_c$ can \emph{decrease}
$\Phi$, and the monotonicity that the outer convergence proof of
\cref{sec:proposed} rests on is lost with it.

To enforce monotone ascent we perform spherical linear interpolation (SLERP)
on the unit sphere \cite{absil-mahony-sepulchre-2008}.
After phase-aligning $\widetilde{\bm{f}}_c$ so that
$\re{\widetilde{\bm{f}}_c\herm \bm{f}_c^{(k)}} \geq 0$, define
\begin{equation}\label{eq:slerp}
  \bm{f}_c(t) = \frac{\sin\!\br{(1{-}t)\theta}}{\sin\theta}\,
    \bm{f}_c^{(k)}
  + \frac{\sin(t\theta)}{\sin\theta}\, \widetilde{\bm{f}}_c,
\end{equation}
with $\theta \triangleq \arccos(\widetilde{\bm{f}}_c\herm
\bm{f}_c^{(k)}) \in [0, \pi/2]$ and $t \in (0,1]$.

Setting $\phi(t) \triangleq \Phi(\bm{p}, \bm{f}_c(t), \bm{f}_s)$ and
differentiating at $t=0$, one can easily show that $\phi^{\prime}(0)>0$,
thus a $t$ satisfying the Armijo sufficient-ascent condition
always exists and can be found by backtracking \cite{absil-mahony-sepulchre-2008}.
The full procedure is described in \cref{alg:wireless}, and we now
characterize its convergence.

\begin{algorithm}[t]
\caption{Wireless Power Allocation and Beamforming}
\label{alg:wireless}
\KwIn{Channel $\ch_{m}$; power budget $P$;
      weights $\mu_C, \mu_S$;
      tolerances $\epsilon_{\mathrm{in}}, \epsilon_{\mathrm{out}}$}
\KwOut{$\bm{p}^\star,\, \bm{f}_c^\star,\, \bm{f}_s^\star$}
Initialize $\bm{p},\, \bm{f}_c,\, \bm{f}_s$\;
\Repeat{$|\Phi - \Phi_{\mathrm{prev}}|
  / \max\{1,\, |\Phi_{\mathrm{prev}}|\} < \epsilon_{\mathrm{out}}$}{
  $\bm{p} \leftarrow$ Solve \eqref{eq:wireless_stencil} for
    fixed $\bm{f}_c, \bm{f}_s$\;
  $\bm{f}_s \leftarrow \bm{v}_{\max}(\bm{M}_s)$\;
  \Repeat{$\norm{\bm{f}_c^{(k+1)} - \bm{f}_c^{(k)}} < \epsilon_{\mathrm{in}}$}{
    $\widetilde{\bm{f}}_c \leftarrow
      \bm{v}_{\max}(\bm{M}(\bm{f}_c^{(k)}))$\;
    $\theta \leftarrow \arccos(
      \widetilde{\bm{f}}_c\herm \bm{f}_c^{(k)})$\;
    $t \leftarrow$ Backtracking on $\phi(t)$
      via~\cref{eq:slerp}\;
    $\bm{f}_c^{(k+1)} \leftarrow \bm{f}_c(t)$\;
  }
}
\end{algorithm}

\begin{proposition}
\label{prop:wireless_conv}
\Cref{alg:wireless} converges to a coordinatewise optimum of
\eqref{eq:wireless_stencil}.
\end{proposition}
\begin{proof}[Proof (Sketch)]
Line 3 of~\cref{alg:wireless} solves a concave program globally, line 4
maximizes a Rayleigh quotient, and lines 5 to 10 satisfy the Armijo
ascent condition~\cite{absil-mahony-sepulchre-2008}, so each block
update is non-decreasing. As $\Phi$ is continuous on the compact
$\mathcal{W}$, the objective values converge and $\phi^{\prime}(0) \to 0$,
so any limit point attains $\lambda_{\max}(\bm{M}(\bm{f}_c))$. Since the
logarithm is concave in $\normsq{\ch_m \bm{f}_c}$, that Rayleigh
quotient majorizes $\Phi$, hence no single-block perturbation increases
it~\cite{grippo-sciandrone-2000-orl}.
\end{proof}

Each block update costs $\mathcal{O}(M\nt^2 + \nt^3)$ per slot. The
Gram matrices $\ch_{m}\herm \ch_{m}$ are formed once at
$\mathcal{O}(M\nr\nt^2)$ and reused, so each assembly of $\bm{M}_s$ and
$\bm{M}(\bm{f}_c)$ costs $\mathcal{O}(M\nt^2)$, each dominant
eigenvector $\mathcal{O}(\nt^3)$, and the power step $\mathcal{O}(M)$
per dual bisection~\cite{boyd2004convex}, bringing the total
computational cost to $\mathcal{O}(\nt^3)$.
A semidefinite relaxation would instead lift
$\bm{f}_c$ to an $\nt \times \nt$ matrix and pay at least
$\mathcal{O}(\nt^{4.5})$ per solve plus rank-one
recovery~\cite{luo-ma-so-ye-zhang-2010-spm-sdr}.

\section{Control and Estimation}
\label{sec:control}

For fixed $\bm{W}$, problem~\eqref{eq:problem} reduces to
\begin{align}\label{eq:opt_ctrl_pb}\tag{P-C}
    \min_{\bm{U}} \;J(\bm{U}, \bm{W})
    \quad\text{s.t.} \quad \bu_n \in \mathcal{U},\quad
    \bu_n = \pi(\xhat_n),\quad \forall n,
\end{align}
a nonlinear stochastic control and estimation problem, intractable in
general under partial observation. We adopt
iLQG~\cite{li-todorov-2007-iLQG}, which linearizes about a nominal
trajectory, solves the resulting LQG subproblem in closed form by the
separation principle, and updates the nominal until
convergence~\cite{roulet-srinivasa-drusvyatskiy-harchaoui-2019-icml}.

\paragraph{Linearization}
Let $(\overline{\bm{X}}, \overline{\bm{U}})$ be a nominal trajectory
obtained by rolling out a feasible $\overline{\bm{U}}$ through
\cref{eq:dyn-compact}. Setting $\x_n = \xbar_n + \xdel_n$,
$\bu_n = \ubar_n + \udel_n$, $\y_n = \ybar_n + \ydel_n$ and
expanding to first order yields
\begin{align}\label{eq:syslin1}
    \xdel_{n+1} &= \fx\xdel_n + \fu\udel_n + \bvup_n , \\
    \ydel_{n+1} &= \gx\xdel_n + \gu\udel_n + \bw_n , \label{eq:syslin2}
\end{align}
and the linear-quadratic approximation of the stage cost
\begin{equation}\label{eq:costquad}
  \begin{aligned}
    &c_n(\xdel_n, \udel_n) = c_n
    + \begin{bmatrix} \xdel_n \\ \udel_n \end{bmatrix}\tran
       \begin{bmatrix} \cx \\ \cu \end{bmatrix} \\
    &+ \frac{1}{2}
       \begin{bmatrix} \xdel_n \\ \udel_n \end{bmatrix}\tran
       \begin{bmatrix} \cxx & \cux \\ \cxu & \cuu \end{bmatrix}
       \begin{bmatrix} \xdel_n \\ \udel_n \end{bmatrix},
  \end{aligned}
\end{equation}
where all Jacobians and Hessians are evaluated at
$(\xbar_n, \ubar_n)$ and computed via automatic differentiation
(AD) as in~\cite{andrei2025joint}.

\paragraph{Optimal Estimator}
For \cref{eq:syslin1}--\cref{eq:syslin2},
the MSE-optimal estimator
for $\xhdel_n$ exhibits an EKF-like structure~\cite{andrei2025joint,li-todorov-2007-iLQG}:
\begin{align}
    \xhdel_{n+1} &= \fx\xhdel_{n} + \fu\udel_n
    + \bm{K}_n \bm{e}_{\y_n}, \label{eq:opt_est} \\
    \bm{e}_{\y_n} &= \ydel_n - \gx \xhdel_{n} - \gu\udel_n, \nonumber \\
    \kn &= \fx \sige_{n} \gx\tran (\gx \sige_{n} \gx\tran + \sigw )^{-1}, \label{eq:opt_filter}\\
    \sige_{n+1} &= (\fx - \kn\gx)\sige_n \fx\tran + \sigv, \label{eq:opt_err_cov}
\end{align}
with $\sige_0 = \sigv$. The measurement Jacobian $\gx$ derives from the
wireless model $\bm{g}_n$ in \cref{eq:meas-full}, so the estimator
operates directly on the received signal and the gains $\kn$ depend on
the nominal trajectory, coupling estimation quality to trajectory
design.

\paragraph{Optimal Controller}
For affine control deviations
$\udel_n^* = \lff + \lfb\,\xhdel_n$, the backward pass yields
\begin{equation}
    \lff = -(\bm{R}_n + \alpha\eye)^{-1} \bm{r}_n, \quad \lfb = -(\bm{R}_n + \alpha\eye)^{-1} \bm{P}_n, \label{eq:optctrl}
\end{equation}
for $n = N{-}1, \dots, 0$, with backward-pass coefficients
$\bm{r}_n, \bm{R}_n, \bm{P}_n$
and adaptive
regularizer $\alpha > 0$ ensuring $\bm{R}_n \succ
\bm{0}$ computed as in~\cite{andrei2025joint, li-todorov-2007-iLQG}.

\paragraph{Forward Pass}
Since \cref{eq:optctrl} is derived from the quadratic model
\cref{eq:costquad}, it is valid only near the nominal, so the full step
$\lff$ need not decrease the true cost. The forward pass therefore
rolls out one candidate per step size of the grid
\begin{equation}\label{eq:Als}
    \mathcal{A}_{\mathrm{ls}} = \brcur{1,\, \beta,\, \beta^2,\, \dots,\, \beta^{K-1}}, \quad \beta\in(0,1),
\end{equation}
and keeps the best feasible one,
\begin{equation}\label{eq:linesearch}
  \begin{aligned}
    \bu_n(\alpha_{\mathrm{ls}}) &= \ubar_n
      + \alpha_{\mathrm{ls}}\,\lff + \lfb\,\xdel_n, \\
    \alpha^{\star}_{\mathrm{ls}} &= \arg\min_{\alpha_{\mathrm{ls}}
      \in \mathcal{A}_{\mathrm{ls}}} \brcur{J(\alpha_{\mathrm{ls}}) :
      \bu_n(\alpha_{\mathrm{ls}}) \in \mathcal{U}\; \forall n},
  \end{aligned}
\end{equation}
all candidates evaluating in parallel. The regularizer is scaled by
$\rho_-$ on success and by $\rho_+$ otherwise, and the recursion stops
once $|J^{\mathrm{new}} - J|/|J| < \varepsilon$, returning
$(\bm{X}^\star, \bm{U}^\star)$ and the state estimate
$\widehat{\bm{X}}^\star$ from
\cref{eq:opt_est}--\cref{eq:opt_err_cov} along the converged nominal.
\Cref{alg:ilqg} summarizes the procedure. One iteration costs
$\mathcal{O}(N M \nr N_x (\nt {+} N_x))$ for the Jacobians of
$\bm{g}_n$ and $\mathcal{O}(N N_x^3)$ for the filter and backward
recursions, the cubic term staying in $N_x$ rather than $N_y = 2M\nr$
because isotropic $\sigw$ reduces~\cref{eq:opt_filter} to a solve of
size $N_x$.

\begin{algorithm}[t]
\DontPrintSemicolon
\caption{iLQG with step-size-grid refinement}
\label{alg:ilqg}
\KwIn{$\xbar_0$, $\overline{\bm{U}}^{(0)}$,
      $\mathcal{A}_{\mathrm{ls}}$,
      $\alpha_{\mathrm{init}}$,
      $\rho_+, \rho_-$,
      $\varepsilon$, $N_{\mathrm{it}}$}
\KwOut{$\bm{X}^{\star}$, $\bm{U}^{\star}$,
       $\widehat{\bm{X}}^{\star}$}
$\overline{\bm{X}}^{(0)} \leftarrow$
  rollout of $\overline{\bm{U}}^{(0)}$ via~\cref{eq:dyn-compact}\;
$J \leftarrow J_0(\overline{\bm{X}}^{(0)}, \overline{\bm{U}}^{(0)})$,
$\;\alpha \leftarrow \alpha_{\mathrm{init}}$\;
Compute $(\fx, \fu, \gx, \gu)$
  and $\kn$ via~\cref{eq:opt_filter,eq:opt_err_cov}\;
\For{$i = 1, \dots, N_{\mathrm{it}}$}{
  $(\lff, \lfb)_{n=0}^{N-1}$ via~\cref{eq:optctrl},
    backward in $n$\;
  Roll out $\mathcal{A}_{\mathrm{ls}}$ in parallel, take
    $\alpha_{\mathrm{ls}}^{\star}$ via~\cref{eq:linesearch}\;
  \eIf{$J(\alpha_{\mathrm{ls}}^{\star}) < J$ \textbf{and}
       $\bm{R}_n \succ \bm{0}$}{
    accept $\alpha_{\mathrm{ls}}^{\star}$, $\alpha \leftarrow \rho_-\alpha$\;
    \lIf{$|J(\alpha_{\mathrm{ls}}^{\star}) - J|/|J| < \varepsilon$}{\textbf{break}}
    $J \leftarrow J(\alpha_{\mathrm{ls}}^{\star})$\;
  }{
    $\alpha \leftarrow \rho_+\, \alpha$\;
  }
  Recompute Jacobians and $\kn$\;
}
$\widehat{\bm{X}}^{\star}$ via~\cref{eq:opt_est}\;
\Return $(\bm{X}^{\star}, \bm{U}^{\star},
  \widehat{\bm{X}}^{\star})$\;
\end{algorithm}

\section{Proposed Approach}
\label{sec:proposed}

The coupling in \eqref{eq:problem} is bidirectional. The wireless
variables $\bm{W}$ influence the trajectory through the estimation
quality (filter gains depend on the signal-to-noise ratio allocated to
sensing), while the trajectory determines the state-dependent channels
$\ch_{m,n}(\x_n)$ that the wireless optimizer sees. We break this
circular dependence by alternating between two blocks. Block~\textbf{(M)},
motion and estimation, runs \cref{alg:ilqg} at fixed $\bm{W}$ to produce
an updated trajectory and state-estimate sequence. Block~\textbf{(W)},
wireless allocation, runs \cref{alg:wireless} at each slot independently
for the fixed trajectory to produce updated powers and beamformers.
The overall procedure is summarized in \cref{alg:proposed}. The
following proposition characterizes the block-stationarity of the
resulting solution.

\begin{algorithm}[t]
\caption{Joint ISAC Resource Allocation and Control}
\label{alg:proposed}
\KwIn{$\x_0$; reference $\{\x_n^{\mathrm{ref}}\}_{n=0}^N$;
      weights $(\mu_t, \mu_C, \mu_S)$; tolerance $\epsilon$}
\KwOut{$\bm{X}^\star,\, \bm{U}^\star,\, \widehat{\bm{X}}^\star,\, \bm{W}^\star$}
Initialize $\bm{U}^{(0)} \leftarrow \bm{0}$,\;
\quad $\bm{W}^{(0)}$ to uniform power and beamformers\;
\For{$i = 1, 2, \dots$}{
  $(\bm{X}^{(i)}, \bm{U}^{(i)}, \widehat{\bm{X}}^{(i)}) \leftarrow$
    \cref{alg:ilqg} with $\bm{W}^{(i-1)}$\;
  \lIf{$|J^{(i)} - J^{(i-1)}| / |J^{(i-1)}| < \epsilon$}{\textbf{stop}}
  \For{$n = 0, \dots, N$}{
    $(\bm{p}_n^{(i)}, \precn^{(i)}) \leftarrow$
      \cref{alg:wireless} at $\xbar_n^{(i)}$\;
  }
}
\end{algorithm}

\begin{proposition}
\label{prop:outer_conv}
The cost sequence $\{J^{(i)}\}_{i\geq 0}$ generated by \cref{alg:proposed} is
monotonically non-increasing and converges. Every limit point
$(\bm{X}^\star, \bm{U}^\star, \bm{W}^\star)$ is block-stationary:
$\bm{W}^\star$ is a coordinate-wise optimum of the wireless subproblem
(\cref{prop:wireless_conv}), and $(\bm{X}^\star, \bm{U}^\star)$ is
an iLQG fixed point with zero feedforward correction.
\end{proposition}
\begin{proof}[Proof (Sketch)]
Each block update is non-increasing by construction. Block~(W) solves
a per-slot concave-plus-eigenvector program, and Block~(M) accepts only
cost-reducing steps via the line-search grid.
The objective is bounded below, since the tracking cost is non-negative,
the rate and sensing SNR are bounded on the compact feasible set by the power
budget and from the bounded channel norms,
which results from the trajectory lying in a compact set.
A monotone bounded sequence converges and vanishing inter-iterate
improvement forces both blocks to their respective stationarity
conditions.
\end{proof}

Note that the guarantee is local and first-order, since~\eqref{eq:problem} is
non-convex and different initializations might reach different
block-stationary points.
Nonetheless, our preliminary results with different initializations show that our method
is insensitive to these factors.
With the per-slot wireless cost of \cref{sec:wireless} and the iLQG
cost of \cref{sec:control}, both blocks are linear in $N$ and $M$, at
worst cubic in $\nt$ and $N_x$, and no semidefinite program is solved.

\section{Numerical Results}
\label{sec:numerical}

We consider a bistatic mmWave scenario ($f_c = 26\,\mathrm{GHz}$,
$N_T\!=\!N_R\!=\!4$, $M\!=\!96$ REs, $N\!=\!20$ slots,
$\Delta T\!=\!0.1$\,s, $P\!=\!1$\,W) with the BS east, the target
northwest, and the goal due south of the UE, so approaching any one
attractor recedes from the other two. The weights
$(\mu_t,\mu_C,\mu_S)$ sweep a 192-point simplex grid. From random
beamformer initialization, \cref{alg:wireless} converges in a median of
two iterations (${\sim}11$\,ms per slot), validating
\cref{prop:wireless_conv}.

\begin{figure*}[t]
  \centering
  \input{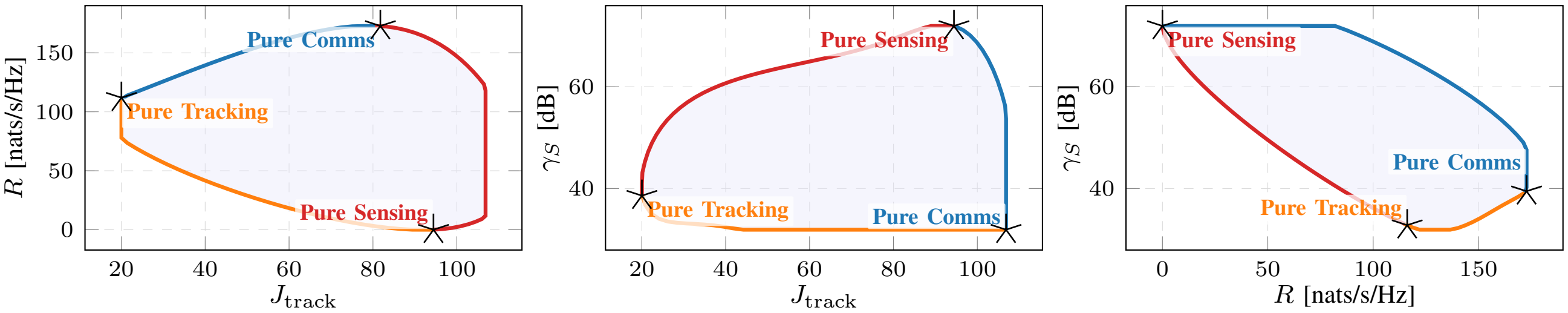}
  \caption{Slices of the CDG region. Stars mark the pure-objective
  corners and the shaded area is the achievable region.}
  \label{fig:cdg}
\end{figure*}

\begin{figure}[t]
  \centering
  \definecolor{tabblue}{HTML}{1F77B4}
\definecolor{taborange}{HTML}{FF7F0E}
\definecolor{tabred}{HTML}{D62728}
\definecolor{tabgreen}{HTML}{2CA02C}
\definecolor{dimgray}{HTML}{696969}
\definecolor{hullcolor}{HTML}{E6E6FA}
\begin{tikzpicture}
\begin{axis}[
  name=leftax,
  width=0.55\columnwidth,      %
  height=72pt,                 %
  scale only axis,
  xlabel={Outer iteration $i$},
  ylabel={$J^{(i)}$},
  ylabel style={color=tabblue},
  yticklabel style={color=tabblue},
  axis y line*=left,
  xmin=0.5, xmax=15.5,
  ymin=-1600.0, ymax=-0.0,
  grid=major,
  grid style={dashed, gray!40, line width=0.3pt},
  tick label style={font=\footnotesize},
  label style={font=\footnotesize},
  legend style={
    at={(0.97,0.97)}, anchor=north east,
    font=\footnotesize,
    draw=gray!60, fill=white, fill opacity=0.9,
    text opacity=1,
  },
]
\addplot[tabblue, thick, mark=*, mark size=1.5pt, mark options={solid}]
  coordinates { (1,-94.1559) (2,-346.722) (3,-1108.55) (4,-1275.78) (5,-1391.37) (6,-1415.22) (7,-1414.77) (8,-1414.77) 
     (9,-1414.77) (10,-1414.77) (11,-1414.77) (12,-1414.77) (13,-1414.77) (14,-1414.77) (15,-1414.77) };
\addlegendentry{Control Objective}
\addlegendimage{tabred, thick, dashed, mark=square*, mark size=1.3pt}
\addlegendentry{Estimation Error}
\end{axis}

\begin{axis}[
  width=0.55\columnwidth,      %
  height=72pt,                 %
  scale only axis,
  axis y line*=right,
  axis x line=none,
  ylabel={$\frac{1}{N}\sum_n \mathrm{tr}(\boldsymbol{\Sigma}^e_n)$},
  ylabel style={color=tabred},
  yticklabel style={color=tabred},
  xmin=0.5, xmax=15.5,
  ymin=0.00088661654, ymax=0.0010069089,
  tick label style={font=\footnotesize},
  label style={font=\footnotesize},
]
\addplot[tabred, thick, dashed, mark=square*, mark size=1.3pt, mark options={solid}]
  coordinates { (1,0.00100144) (2,0.000892084) (3,0.000899637) (4,0.000899587) (5,0.00090205) (6,0.000902044) (7,0.000902038) (8,0.000902038) 
     (9,0.000902038) (10,0.000902038) (11,0.000902038) (12,0.000902038) (13,0.000902038) (14,0.000902038) (15,0.000902038) };
\end{axis}
\end{tikzpicture}\\[2pt]
  \definecolor{tabblue}{HTML}{1F77B4}
\definecolor{taborange}{HTML}{FF7F0E}
\definecolor{tabred}{HTML}{D62728}
\definecolor{tabgreen}{HTML}{2CA02C}
\definecolor{dimgray}{HTML}{696969}
\definecolor{hullcolor}{HTML}{E6E6FA}
\begin{tikzpicture}
\begin{axis}[
  width=0.72\columnwidth,      %
  height=114pt,               %
  xlabel={$x$ [m]},
  ylabel={$y$ [m]},
  axis equal,
  xmin=-10, xmax=6.5, ymin=-0.8, ymax=10.5,  %
  grid=major,
  grid style={dashed, gray!30, line width=0.2pt},
  tick label style={font=\footnotesize},
  label style={font=\small},
  legend style={                 %
    at={(0.5,-0.34)}, anchor=north,%
    font=\footnotesize, legend columns=3,
    draw=none, fill=none,
    cells={anchor=west},
  },
]
\addplot[only marks, mark=square*, mark size=4pt, mark options={fill=dimgray, draw=black, line width=0.4pt}]
  coordinates { (6,5) };
\addlegendentry{BS}
\addplot[only marks, mark=star, mark size=8pt, mark options={fill=tabred, draw=black, line width=0.4pt}]
  coordinates { (-6,5) };
\addlegendentry{Target}
\addplot[only marks, mark=x, mark size=5pt, mark options={tabgreen, line width=2pt}]
  coordinates { (0,0) };
\addlegendentry{Goal}
\addplot[only marks, mark=*, mark size=3.5pt, mark options={fill=black}]
  coordinates { (0,10) };
\addlegendentry{$\mathrm{UE}_0$}
\addplot[taborange, line width=1.5pt, mark=none] coordinates { (0,10) (0,10) (-8.88178e-16,0.0864544) (-0.00683132,0.0518243) (0.0786581,0.23423) (0.0553942,0.113843) (0.162867,0.129186) (0.125059,0.0963553) 
     (0.167092,0.137223) (0.134667,0.13384) (0.131938,0.130852) };
\addlegendentry{Pure Tracking}
\draw[-{Stealth[length=3pt, width=2pt]}, taborange, thick]
  (axis cs:0.1330,0.1320) -- (axis cs:0.1319,0.1309);
\addplot[tabblue, line width=1.5pt, mark=none] coordinates { (0,10) (0,10) (2.53761,9.60253) (3.92689,7.93218) (5.22535,6.49774) (5.70037,5.75748) (5.99254,5.02389) (5.9918,5.02952) 
     (6.00057,5.00516) (6.00065,5.01081) (5.99852,5.00059) };
\addlegendentry{Pure Comms}
\draw[-{Stealth[length=3pt, width=2pt]}, tabblue, thick]
  (axis cs:5.9994,5.0047) -- (axis cs:5.9985,5.0006);
\addplot[tabred, line width=1.5pt, mark=none] coordinates { (0,10) (0,10) (-0.827905,8.47706) (-6.18369,4.82466) (-7.90537,3.56764) (-7.88871,3.57998) (-7.82432,3.65065) (-6.84346,4.31226) 
     (-6.15457,5.04398) (-7.0266,6.84032) (-9.27319,8.63042) };
\addlegendentry{Pure Sensing}
\draw[-{Stealth[length=3pt, width=2pt]}, tabred, thick]
  (axis cs:-8.3746,7.9144) -- (axis cs:-9.2732,8.6304);
\addplot[black, line width=1.5pt, mark=none] coordinates { (0,10) (0,10) (1.11353,8.42955) (2.29881,3.65112) (2.05534,2.7283) (1.95316,1.51914) (1.19843,0.391992) (1.34021,0.814359) 
     (1.43558,1.02122) (1.5843,1.58874) (1.785,2.16802) };
\addlegendentry{Balanced}
\draw[-{Stealth[length=3pt, width=2pt]}, black, thick]
  (axis cs:1.7047,1.9363) -- (axis cs:1.7850,2.1680);
\end{axis}
\end{tikzpicture}
  \caption{Top: outer-loop convergence at equal weights, the blue
  left-axis curve $J^{(i)}$ and the red right-axis curve the
  estimation-error trace, whose monotone co-descent validates
  \cref{prop:outer_conv}. Bottom: UE trajectories under four weight
  settings, each pure objective pulling toward its attractor while
  balanced weights compromise.}
  \label{fig:convergence}
\end{figure}
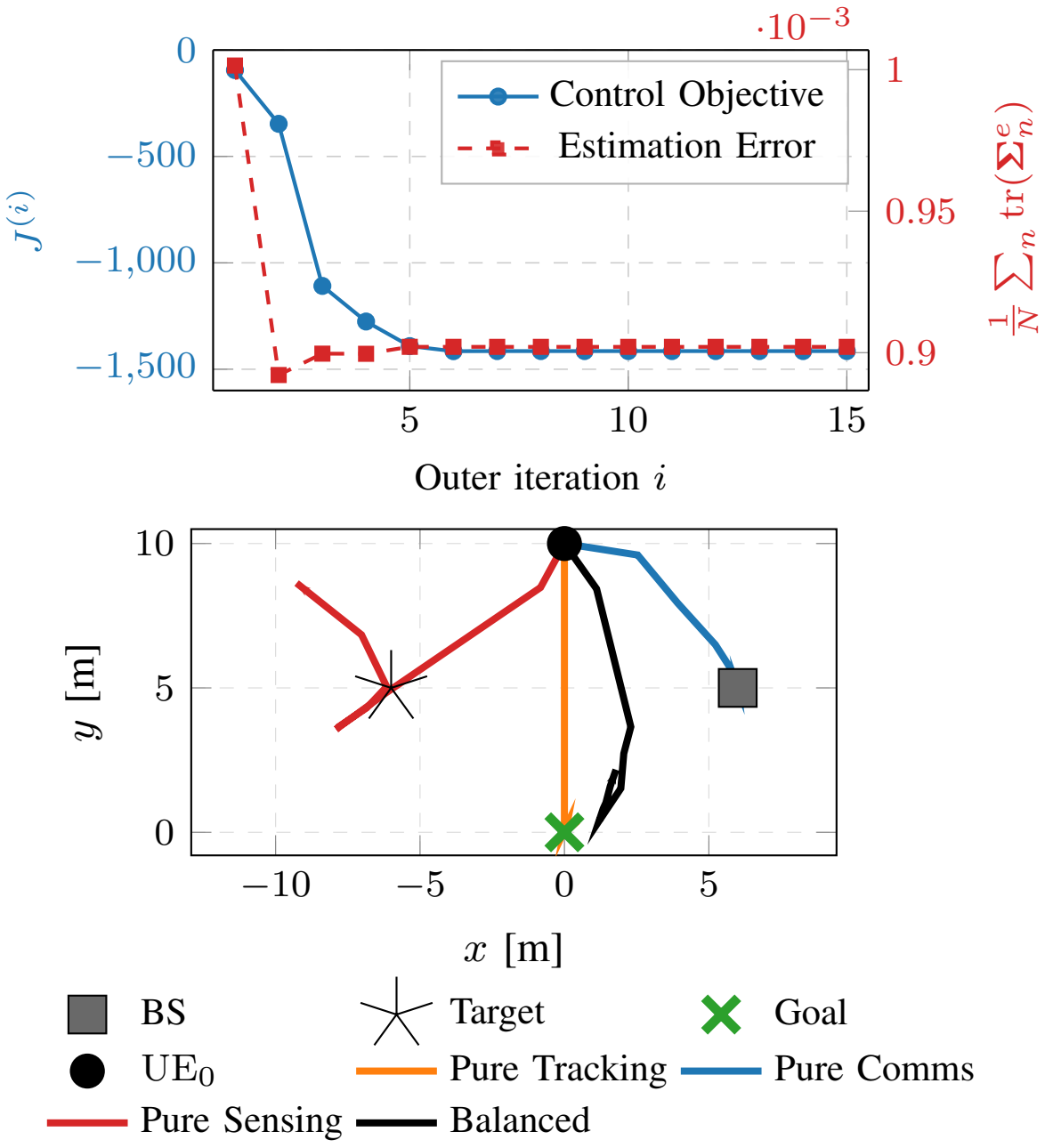

\paragraph{Convergence}
\Cref{fig:convergence} (top) shows $J^{(i)}$ and the mean estimation-error
trace $\frac{1}{N}\sum_{n}\tr{{\bm{\Sigma}}_{n}^{e,(i)}}$ against the
outer iteration at equal weights. Both decrease monotonically and
plateau after six iterations, confirming \cref{prop:outer_conv}. That
the estimation error descends alongside $J^{(i)}$ is notable, since
every re-allocation steers power and beamforming toward better sensing
geometry along the updated trajectory, so the alternation improves
estimation quality as well as cost.

\paragraph{Trajectory Behaviour}
\Cref{fig:convergence} (bottom) shows UE trajectories under four weightings.
Pure tracking ($\mu_C\!=\!\mu_S\!=\!0$) runs straight to the goal, pure
comms ($\mu_t\!=\!\mu_S\!=\!0$) pulls east toward the BS to maximize
$\beta_1(\x_n)$, and pure sensing ($\mu_t\!=\!\mu_C\!=\!0$) first
approaches the target to strengthen $\beta_2(\x_n)$, then veers off to
widen the bistatic aperture once distance returns diminish. The
balanced case detours toward the BS, settles near the goal, then aligns
with the target. The state-dependent channel is what translates cost
weights into motion.

\paragraph{CDG Region}
We define the horizon-aggregated tracking cost
$J_{\mathrm{track}} \triangleq \sum_{n=0}^{N} c^{(tr)}_n(\x_n, \bu_n)$,
total rate $R \triangleq \sum_{n=0}^{N} R_n$, and total sensing SNR
$\gamma_S \triangleq \sum_{n=0}^{N} \gamma_{S,n}$.
\Cref{fig:cdg} projects the achievable
$(J_{\mathrm{track}}, R, \gamma_S)$ region onto three pairwise planes,
each point a weight triplet and each boundary a Pareto frontier, with
the pure-weight settings at its corners. The left panel mirrors the
trajectory picture, pure tracking reaching the goal with little
deviation but low rate, pure comms maximizing rate through the BS
detour at large tracking error, and the center panel tells the same
story for sensing. In the right panel both wireless metrics improve
together over a wide range, since moderate deviations shorten the
BS-to-UE and target-to-UE links at once.
Only near the pure-objective extremes do rate and sensing SNR compete
for power and beamforming resources. This confirms that the framework
extracts substantial wireless gains from modest departures from the
shortest path, and that the trade-off is mediated primarily by
trajectory geometry rather than the per-slot power split.

\section{Conclusions}
\label{sec:conclusions}

We proposed a provably convergent framework jointly designing wireless
resource allocation, state estimation, and motion control for a robotic
UE in bistatic ISAC. The alternation converges monotonically to a
block-stationary point pairing a coordinatewise-optimal allocation with
an iLQG fixed point, at per-iteration cost linear in the horizon and
the resource-element count. Global optimality certificates, multi-user
ISAC, and NLoS environments are natural next steps.

\bibliographystyle{IEEEtran}
\bibliography{references}

\end{document}